\documentclass[trackchanges]{aastex701}
\usepackage{subcaption}

\begin{document}

\title{Predictions and Constraints for the First Roman Coronagraph Target Planets in Reflected-Light: Implications for Detections and Non-Detections}

\author[orcid=0000-0002-4031-6400]{Isabela G. Huckabee}
\affiliation{Department of Astronomy, Cornell University, Ithaca, NY, USA}
\affiliation{Carl Sagan Institute, Cornell University, Ithaca, NY, USA}
\email[show]{igh7@cornell.edu}  

\author[orcid=0000-0002-8711-7206]{Dmitry Savransky} 
\affiliation{Sibley School of Mechanical and Aerospace Engineering, Cornell University, Ithaca, NY, USA}
\affiliation{Carl Sagan Institute, Cornell University, Ithaca, NY, USA}
\email{ds264@cornell.edu}
\affiliation{Department of Astronomy, Cornell University, Ithaca, NY, USA}

\author[orcid=0000-0002-8507-1304
]{Nikole K. Lewis}
\affiliation{Department of Astronomy, Cornell University, Ithaca, NY, USA}
\affiliation{Carl Sagan Institute, Cornell University, Ithaca, NY, USA}
\email{nkl35@cornell.edu}

\author[orcid=0000-0002-6721-3284]{Sarah E. Moran}
\affiliation{Department of Astronomy, University of Maryland College Park, College Park, MD, USA}
\email{semoran@umd.edu}

\author[orcid=0000-0002-5251-2943]{Mark S. Marley}
\affiliation{Lunar and Planetary Laboratory and Department of Planetary Sciences, University of Arizona, Tucson, AZ, USA}
\email{marksmarley@arizona.edu}

\author[orcid=0000-0002-4894-193X]{Samantha N. Hasler}
\affiliation{Space Telescope Science Institute (STScI), 3700 San Martin Drive, Baltimore, MD 21218, USA}
\email{shasler@stsci.edu}

\author[orcid=0000-0003-3708-241X]{Aneesh Baburaj}
\affiliation{Center for Interdisciplinary Exploration and Research in Astrophysics (CIERA), Northwestern University, Evanston, IL 60201, USA}
\email{ababuraj@northwestern.edu}

\author[orcid=0000-0003-1212-7538]{Bruce Macintosh}
\affiliation{Department of Astronomy and Astrophysics, University of California, Santa Cruz, Santa Cruz, CA, USA}
\email{bamacint@ucsc.edu}

\author[0000-0002-9420-4455,gname='Brianna',sname='Lacy']{Brianna Lacy}
\affiliation{NASA Ames Research Center, Moffett Field, CA 94035, USA}
\email{brianna.i.lacy@gmail.com}

\author[orcid=0000-0001-8466-9622
]{{\'O}scar Carri{\'o}n-Gonz{\'a}lez}
\affiliation{Max Planck Institute for Astronomy, Königstuhl 17, 69117 Heidelberg, Germany}
\email{oscarrion@mpia.de}

\author[orcid=0000-0002-3414-784X
]{Jorge Llop-Sayson}
\affiliation{Jet Propulsion Laboratory, California Institute of Technology, 4800 Oak Grove Drive, Pasadena, CA 91109, USA}
\email{jorge.llop.sayson@jpl.nasa.gov}

\author[0000-0002-5407-2806,gname='Vanessa',sname='Bailey']{Vanessa P.\ Bailey}
\affiliation{Jet Propulsion Laboratory, California Institute of Technology, 4800 Oak Grove Drive, Pasadena, CA 91109, USA}
\email{vanessa.bailey@jpl.nasa.gov}

\author[0000-0002-7325-5990,gname='Ellis',sname='Bogat']{Ellis Bogat}
\affiliation{Aix Marseille Univ, CNRS, CNES, LAM, Marseille, France}
\email{ellis.bogat@lam.fr}

\author[0000-0003-1939-6351,gname='Wolfgang',sname='Brandner']{Wolfgang Brandner}
\affiliation{Max Planck Institute for Astronomy, Königstuhl 17, 69117 Heidelberg, Germany}
\email{brandner@mpia.de}

\author[0000-0001-8627-0404,gname='Julien',sname='Girard']{Julien H.\ Girard}
\affiliation{Space Telescope Science Institute (STScI), 3700 San Martin Drive, Baltimore, MD 21218, USA}
\email{jgirard@stsci.edu}

\author[0000-0001-9994-2142,gname='Justin',sname='Hom']{Justin Hom}
\affiliation{Steward Observatory and Department of Astronomy, The University of Arizona, 933 N Cherry Ave, Tucson, AZ 85719, USA}
\email{jrhom@arizona.edu}

\author[orcid=0000-0001-5173-2947]{Clarissa Do {\'O}}
\affiliation{Department of Astronomy, California Institute of Technology, Pasadena, CA, USA}
\email{cdoo@caltech.edu}

\author[0000-0003-3818-408X,gname='Laurent',sname='Pueyo']{Laurent Pueyo}
\affiliation{Space Telescope Science Institute (STScI), 3700 San Martin Drive, Baltimore, MD 21218, USA}
\email{pueyo@stsci.edu}

\author[0000-0003-0774-6502,gname='Jason',sname='Wang']{Jason J. Wang}
\affiliation{Center for Interdisciplinary Exploration and Research in Astrophysics (CIERA), Northwestern University, Evanston, IL 60201, USA}
\affiliation{Department of Physics and Astronomy, Northwestern University, Evanston, IL 60208, USA}
\email{jason.wang@northwestern.edu}

\author[0000-0002-9977-8255,gname='Schuyler',sname='Wolff']{Schuyler Wolff}
\affiliation{Steward Observatory and Department of Astronomy, The University of Arizona, 933 N Cherry Ave, Tucson, AZ 85719, USA}
\email{sgwolff@arizona.edu}

\begin{abstract}

The Nancy Grace Roman Space Telescope Coronagraph Instrument aims to image the first mature giant exoplanets in reflected light. First semester operations include observations of the planets $\epsilon$~Eri~b, $\upsilon$~And~d, and 14~Her~b, which have been confirmed with radial velocity but whose atmospheric compositions are unknown. We model their reflected-light spectra with the radiative transfer code \texttt{PICASO} for a range of intrinsic temperatures, sedimentation efficiencies, and masses. We compare the predicted Roman Coronagraph Band~1 (0.575\,$\mu$m) planet--star flux contrasts with conservative and optimistic performance predictions of the instrument. We find water clouds substantially improve detectability, and models with water clouds are 2--4$\times$ brighter than clear models. $\epsilon$~Eri~b is the most favorable target: several cloudy scenarios exceed the predicted conservative contrast limit, and even a cloud-free scenario exceeds the predicted optimistic contrast limit. No modeled scenario for $\upsilon$~And~d or 14~Her~b exceeds the conservative limit, and only a subset of cloudy scenarios exceed the optimistic limits. Regardless of planet brightness, detection is not guaranteed because the planets may fall outside the Coronagraph's field of view, and the true on-sky performance of the instrument is still unknown. At the optimistic contrast limit, a non-detection of $\epsilon$~Eri~b would suggest a high intrinsic temperature, an absence of water clouds, or deep compact clouds, whereas for the other two planets it would disfavor some water cloud scenarios, with no constraint on their modeled atmospheres at the conservative limit.  
\end{abstract}

\section{Introduction} 
To date, most observations of exoplanet atmospheres have used the transit technique. During a transit, we observe the starlight that passes through a planet's atmosphere as it crosses in front of its host star. Transit photometry and spectroscopy are best suited for short period planets with large scale heights such as hot Jupiters, which do not appear in our own solar system. 
Direct imaging, by contrast, has been used to study long-period, young ($\leq$ 500 Myr), self-luminous gas giant planets \citep[e.g.,][]{Currie23, Chauvin24}. This is because ground-based instruments typically only reach contrasts of $10^{-7}$, which limits direct imaging to young, bright planets. These planets are most easily observed through their thermal emission in the near-infrared where ground-based coronagraphy is more effective, as high-contrast adaptive optics correction is more difficult in the optical \citep{Guyon18}. Conversely, Jupiter, a mature, cold, gas giant is brightest at visible wavelengths, where its spectrum is dominated by reflected sunlight. 
The Nancy Grace Roman Space Telescope Coronagraph Instrument will observe exoplanets in reflected light (RL) for the first time, both mature gas giants like Jupiter and self-luminous planets previously imaged in the near-infrared (see Figure \ref{fig:phasespace}). 

The Roman Coronagraph, classified as a technology demonstration \citep{Mennesson22}, will begin observations in January, 2027 and we focus here on the attempt to capture the first images of a mature gas giant in reflected light. The Coronagraph's first three targets were selected based on orbital fits to existing radial velocity (RV) data, which predicted these planets would lie within the Coronagraph's field of view, bounded by its inner and outer working angles \citep{Wolff26}. However, none of these planets have been detected through imaging. Because these planets had only been previously detected indirectly with stellar RVs \citep[apart from $\epsilon$ Eri b, see][]{LlopSayson21, Thompson2025}, the uncertainties in their predicted positions were non-negligible in relation to the Coronagraph's field of view (however, their orbits are quite well constrained now with recent absolute astrometry measurements from Gaia Data Release 4 \citep[DR4,][]{DoO26, GaiaCollab2026}. In addition, there is no information on their atmospheric properties beyond physically-motivated models (see section \ref{subsec:prevmodels}). In this paper, we establish what atmospheric constraints a Roman Coronagraph Band 1 (0.575 $\mu$m) observation will provide for the first three RL Roman Coronagraph targets in both the case of detections and non-detections. 
\subsection{Roman Coronagraph Observing Modes}
The Roman Coronagraph has two primary coronagraph architectures, the Hybrid Lyot Coronagraph (HLC) and Shaped Pupil Coronagraph (SPC), which are composed of a series of masks in the instrument's pupil and focal planes \citep{Riggs25}. We discuss four mask configurations in this study. 
The narrow field of view (NFOV) mode uses the HLC in Band 1 (0.575 $\mu$m). It covers separations of 151-487 mas. This is the configuration for which the technology demonstration milestone can be met \citep[achieving a flux contrast $\leq$ $10^{-7}$,][]{Cady25}.
The wide field of view (WFOV) mode uses the SPC. In Band 1, it covers separations of 296-1009 mas. In Band 4 (0.825 $\mu$m), it covers separations of 435-1447 mas. Both WFOV modes are supported on a best-effort basis.
We also consider the NFOV HLC mode in Band 4. However, unlike the modes above, it was not tested before flight and is not guaranteed to be commissioned \citep{Riggs25}.
End-to-end optical modeling of the instrument, including wavefront sensing and control, is described in \cite{Krist23}. The analytical performance model relating signal-to-noise ratio to integration time is presented in \cite{Nemati23}.
During thermal vacuum (TVAC) testing, the mean raw contrast in the NFOV HLC configuration was $4.0\times 10^{-8}$ and $2.1\times 10^{-8}$ in the WFOV SPC configuration. These are by no means contrast floors or limits of instrument performance because testing was only required to demonstrate a flux contrast of $10^{-7}$ \citep{Cady25, Poberezhskiy25}.

%\subsection{Previous Attempts to Image a Planet given RV}
%Assessing the detectability of a planet with imaging using existing radial velocity data is a well-documented(studied?) process, and the main takeaway is there is always a chance of not detecting the planet given non negligible radial velocity uncertainties;  the chances of a successful detection decreases with increasing uncertainty on the radial velocity semi-amplitude. In addition, we have completely unknown photometric properties such as the albedo and radius of the planet, as well as uncertainties on phase and zodiacal light (corey paper 2). and completely unknown photometric properties. The chances of a successful detection decreases with increasing uncertainty on the radial velocity semi-amplitude. 

\subsection{Roman's High-Priority Targets from Radial Velocity}

\begin{figure}
    \centering
    \includegraphics[width=0.9\linewidth]{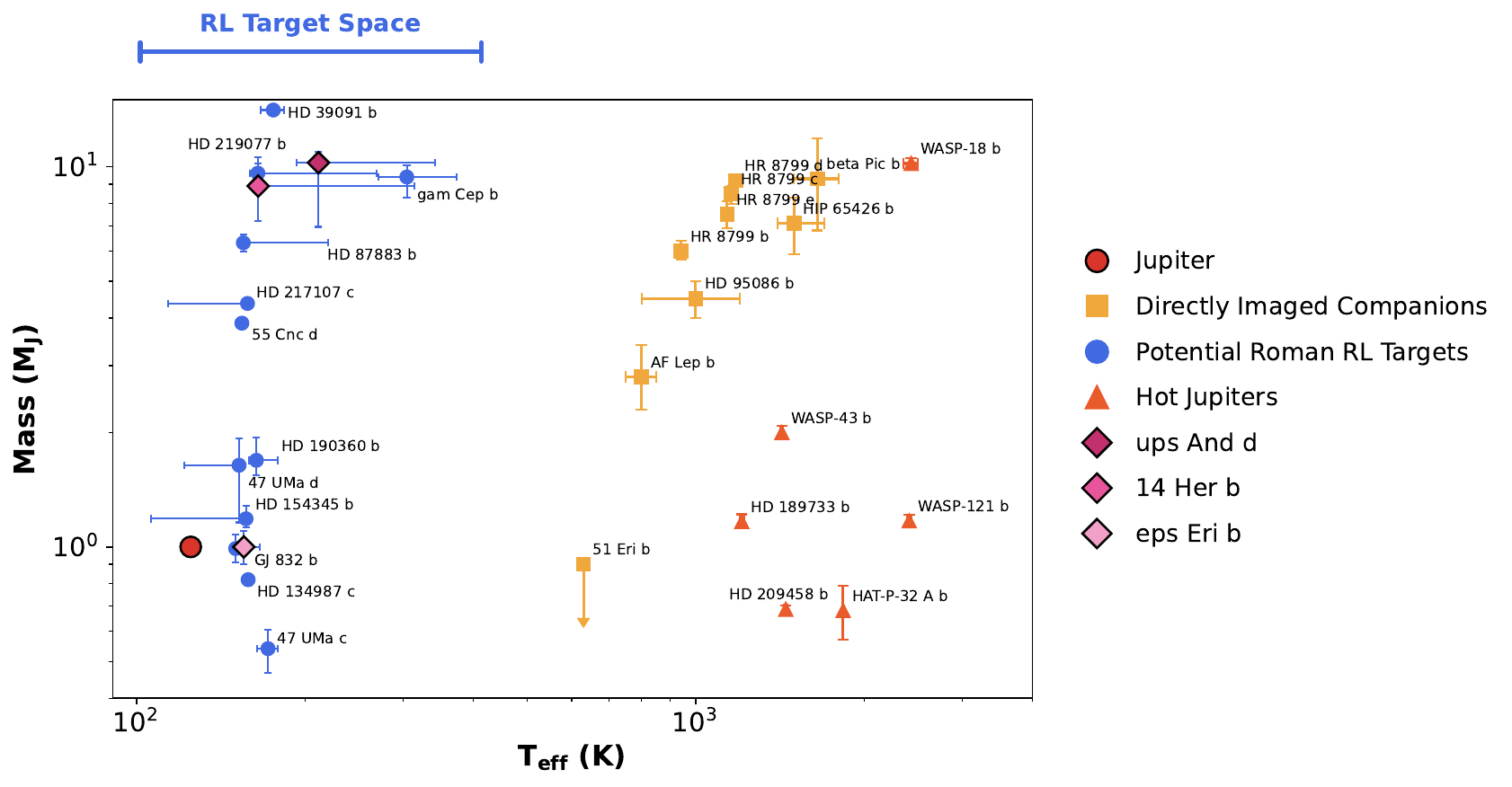}
    \caption{The mass and estimated effective temperature $T_{\text{eff}}$ phase space of potential Roman RL targets (blue circles), a selection of directly imaged companions (yellow squares) and hot Jupiters (red-orange triangles), Roman CGI first semester targets (pink diamonds) and Jupiter (red circle). The sources and methods for deriving mass and $T_{\text{eff}}$ are detailed in the appendix (Tables \ref{tab:di_hj} and \ref{tab:rl_targets}). For all populations (RL, directly imaged companions, and hot Jupiters), $T_{\text{eff}}^4$ = $T_{int}^4 + T_{eq}^4$ where $T_{\text{eff}} \sim T_{int}$ for the self-luminous directly imaged companions and $T_{\text{eff}} \sim T_{eq}$ for the highly irradiated hot Jupiters (see section \ref{subsec:tp} for a discussion of intrinsic temperature $T_{int}$). The RL targets are fundamentally cooler and therefore more akin to our own Jupiter than a Hot Jupiter or brown dwarf. The Roman Coronagraph will be the first instrument to observe planet photometry in this phase space.}
    \label{fig:phasespace}
\end{figure}

Given the available observing modes, the three first semester targets selected for the Roman Coronagraph are  $\epsilon$ Eri b, $\upsilon$ And d, and 14 Her b, \citep[][see Figure \ref{fig:phasespace}]{Wolff26}. During campaign scheduling, these three planets had the highest predicted probability of being observable among all candidate targets. $\epsilon$ Eri b is predicted to be visible in the WFOV Coronagraph mode, and the others in the NFOV Coronagraph mode. These probabilities were derived from orbital fits to RV and samples drawn from photometry models \citep{Savransky19, CarrionGonzalez21, DoO26}. We describe the basic parameters and known constraints of each target in turn below.

$\epsilon$ Eri is a K2 V star at a distance of 3.2 pc. It hosts $\epsilon$ Eri b, the nearest confirmed Jovian analog \citep{Hatzes00}. \cite{Thompson2025} conducted a robust analysis of archival $\epsilon$ Eri b data combining RV and astrometry from several instruments and surveys, and constrained its mass to 0.8--1.1 M$_{J}$. Using this analysis, \cite{LlopSayson2026} more precisely estimate the mass of $\epsilon$ Eri b to  be 0.91$^{+0.04}_{-0.04}$ M$_{J}$. Although earlier studies estimated an age of less than 1 Gyr \citep[e.g.,][]{Mamajek08, Mawet19}, a recent gyrochronology analysis estimates an older age of 1.1$^{+0.1}_{-0.1}$ Gyr \citep{Sanghi2026}. Orbital fits put the semi-major axis of $\epsilon$ Eri b at approximately 3.5 AU \citep{Thompson2025}.
In addition, \cite{Sanghi2026} and \cite{LlopSayson2026} put limits on the planet's mid-infrared flux with the James Webb Space Telescope (JWST) NIRCam's F444W filter. Their upper limits indicate the planet could be cloudy and/or metal enriched (log[M/H] $\geq$ 0 dex).

$\upsilon$ And is a 3.12$^{+0.20}_{-0.24}$ Gyr F8 V star 13.5 pc away with a distant M-dwarf companion. The Roman Coronagraph target, $\upsilon$ And d, is the outermost planet in the system and, along with planets b and c, was discovered with RV \citep{Naef2004, 2010ApJ...715.1203M}. Using astrometry from the The Hubble Space Telescope Fine Guidance Sensor (HST/FGS), \citet{2010ApJ...715.1203M} derived an inclination of 23.758$^\circ$$^{+1.316}_{-1.316}$ and a mass of 10.25$^{+0.7}_{-3.3}$ M$_{J}$. New inclination constraints from Gaia DR4 suggest a lower mass bound around 4 M$_J$ \citep{DoO26}.

14 Her is a K0 V star at 17.9 pc that hosts two giant planets \citep{Butler03}. The outer planet, 14 Her c, has been imaged with JWST \citep{2025ApJ...988L..18B} and the inner planet, 14 Her b, is the Roman Coronagraph target. 14 Her b was originally detected via RV. Analysis of JWST imaging of 14 Her c reveals a mutual inclination of 32$^\circ$ or 142$^\circ$, and dynamically constrains the mass of 14 Her b to be 8.9 M$_J$. The system age is estimated to be 4.6$^{+3.8}_{-1.3}$ Gyr \citep{2025ApJ...988L..18B}.

With the addition of Gaia DR4 constraints \citep{DoO26}, the  position of 14 Her b on January 1 2027 is projected to be close to the edge, but still inside of, the Roman Coronagraph's NFOV. However, both $\epsilon$ Eri b and $\upsilon$ And d could lie outside their respective fields of view (WFOV for $\epsilon$ Eri b and NFOV for $\upsilon$ And d). In addition, the atmospheric properties of all three planets are poorly constrained, having either no constraints at all beyond models or only upper limits on mid-infrared flux from non-detections \citep[e.g., $\epsilon$ Eri b,][]{Sanghi2026, LlopSayson2026}. Our assumptions of the planets' orbits remain largely intact after the integration of RV and Gaia DR4 \citep{GaiaCollab2026, DoO26}, with the exception of $\upsilon$ And d's inclination which is 23$^\circ$ via HST/FGS \citep{2010ApJ...715.1203M} vs. 102$^\circ$ via Gaia DR4 \citep{DoO26}, leading to different assumptions in mass.

%a nice ppt presentation figure but unnecessary in paper
%\begin{figure}
    %\centering
    %\includegraphics[width=0.5\linewidth]{cloudphasespace.png}
    %\caption{The mass and estimated effective temperature phase space of the RL targets with indications of where certain condensates rain out for illustrative purposes (blue circles, red circle for Jupiter). Roman CGI's first semester  targets (pink diamonds) fall within the range where they may have bright water clouds, but in many cases the uncertainties in reflective properties give a wide range to the possible effective temperatures and therefore the possibilities for cloud condensation. For many cases we also do not have prior knowledge on the internal temperature, so the possible temperature range may be larger than indicated here.}
    %\label{fig:cloudphasespace}
%\end{figure}

\subsection{Previous Modeling Efforts and Gaps} \label{subsec:prevmodels}
Imaging solar system analogs is by no means a novel idea, and the concept goes back to at least \cite{Roman59}, in which she discusses the prospects of imaging a planetary system around Alpha Centauri. %She ultimately deems it not possible with the guidance accuracy and the telescope size in space needed at the time. 
Later, \cite{Spitzer62} discussed the prospect and challenges of imaging a 5 AU Jupiter analog from 5 pc away.
\cite{BrownBurrows90} published the first treatment of exoplanet imaging in reflected light with consideration of phase angle from the Hubble Space Telescope, both before the first exoplanet was confirmed and before Hubble's launch.
\cite{Marley99} described reflected light spectra of giant planets for the first time using self-consistent radiative-convective equilibrium atmospheric models, which became the modeling basis of this study (see Section \ref{methods}). Theoretical albedo spectra were also generated in \cite{Sudarsky00}, in which they classified giant planets based on the composition of their clouds. Under their classification scheme, we aim to image class I and class II planets (i.e., NH$_3$ and H$_2$O cloud-dominated objects).

The simplest approximation of a planet's flux contrast is to assume Lambertian scattering, in which each surface element appears equally bright from any viewing direction, with a fixed, arbitrarily prescribed geometric albedo (as in \citealt{BrownBurrows90}). A substantial improvement is the grid of albedo models pre-computed at different phase angles using Chebyshev–Gauss integration from \cite{Batalha2018}, which take heritage from \cite{Marley99} and \cite{Cahoy2010}. This albedo model grid was originally developed to assess what properties of gas giants could be inferred from  planet colors as observed in Roman Coronagraph photometry. The \citet{Batalha2018} grid consists of 9120 models that span metallicities M/H 1--100x solar, semi-major axes $a$ = 0.5--5 AU (as a proxy for equilibrium temperature around a sun-like star), sedimentation efficiency $f_{\text{sed}}$ = 0--6 (see section \ref{subsec:clouds}), and phase angle = 0--180$^\circ$. All their models assume a surface gravity of 25 m/s$^2$. 

In planning observations with the Roman Coronagraph, this grid was adequate for many of the potential Roman RL targets, but not for others, due to the larger range of orbital separations those planets covered. All the RL planets being targeted by Roman have already been detected with RV and/or astrometry, and have some degree of eccentricity. The sparseness of the pre-computed albedo grid in semi-major axis space (1 AU between models from 2--5 AU) resulted in unphysical jumps in estimated planet brightness over time as planets moved throughout their eccentric orbits.

To rectify this for observation planning purposes, we developed dedicated, finely-spaced atmospheric model grids generated in \texttt{PICASO}, a radiative transfer model for planetary atmospheres \citep{picaso}. We then use these models to examine the detectability of each target, the effect of different cloud assumptions, and what a detection or non-detection with the Roman Coronagraph's Band 1 (0.575$\mu m$) would imply about each planet's atmosphere.
Section \ref{methods} outlines our modeling methodology. Section \ref{results} shows modeling results in the Roman Coronagraph Band 1 and the implications of these models based on expected performance of the Roman Coronagraph. Section \ref{discussion} and \ref{conclusions} contain our discussion and conclusion. 
\section{Methods}\label{methods}
%\begin{table*}
%\centering
%\footnotesize
%\caption{Stellar and orbital parameters adopted for $\epsilon$~Eri~b, $\upsilon$~And~d, and 14~Her~b. TICv8 refers to the TESS Input Catalog version 8 \citep{2019AJ....158..138S}.}
%\label{tab:target_params}
%\begin{tabular}{l cl cl cl}
%\hline\hline
% & \multicolumn{2}{c}{$\epsilon$ Eri b} & \multicolumn{2}{c}{$\upsilon$ And d} & \multicolumn{2}{c}{14 Her b} \\
%Parameter & Value & Ref & Value & Ref & Value & Ref \\
%\hline
%$R_\star$ ($R_\odot$)            & 0.7553 &  TICv8        & 1.636 & TICv8       & 1.002 & TICv8 \\
%$\log g_\star$ (cgs)             & 4.61   & TICv8          & 4.07  & TICv8       & 4.39  & TICv8 \\
%$T_{\rm eff,\star}$ (K)          & 5065   & TICv8          & 6105  & TICv8       & 5280  & TICv8 \\
%$[{\rm M/H}]_\star$  (dex)            & -0.05 & TICv8        & 0.101 & TICv8       & 0.4   & TICv8 \\
%$a$ (AU)        & 3.5      & \cite{Thompson2025}    & 2.6 & \cite{Harada25} & 2.8  &  \cite{2025ApJ...988L..18B} \\
%e$                    & 0.06   & %\cite{Thompson2025}    & 0.31  & \cite{Harada25}   & 0.36  & \cite{2025ApJ...988L..18B}  \\
%\hline
%\end{tabular}
%\end{table*}

\subsection{Temperature-Pressure and Chemical Profiles} \label{subsec:tp}

\begin{figure}
    \centering
    \includegraphics[width=0.9\linewidth]{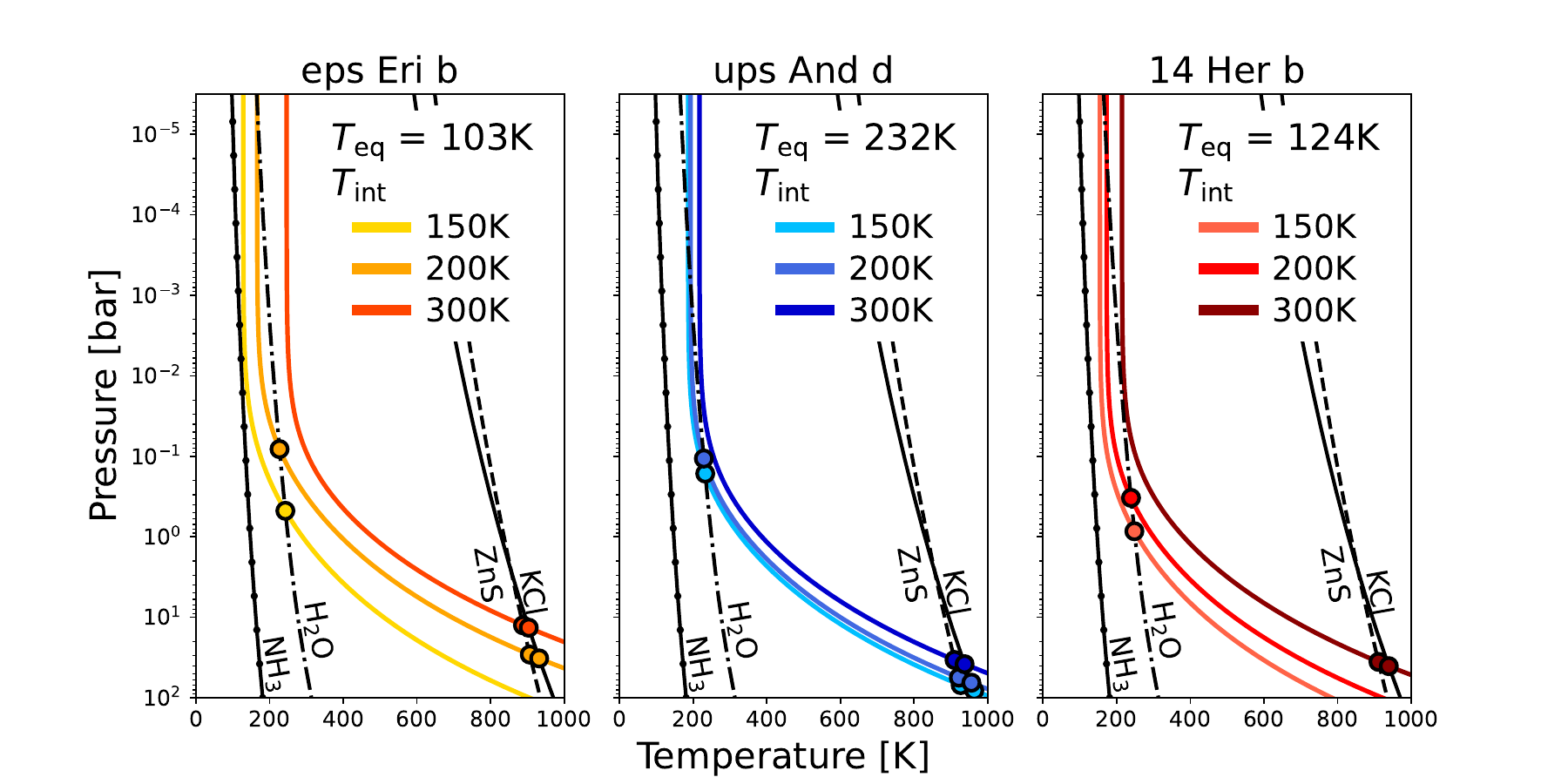}
    \caption{$T(P)$ profiles for $\epsilon$ Eri b (left), $\upsilon$ And d (middle), and 14 Her b (right) using the \cite{MacDonald2018} parameterization at different intrinsic temperatures with the condensation curves of H$_2$O (dashed-dotted), NH$_3$ (dotted), KCl (solid), and ZnS (dashed) denoted in black, including the crossings of any $T(P)$ profiles as circles. These profiles were computed using mass solutions pre-Gaia DR4 (1.0$M_J$, 10.25$M_J$, and 8.9$M_J$ for $\epsilon$ Eri b, $\upsilon$ And d, and 14 Her b respectively). In all cases, the major expected cloud species will be H$_2$O. In addition, an intrinsic temperature of 300K would result in a cloud-free atmospheres for all planets.}
    \label{fig:tpprofiles}
\end{figure}

We adopt the temperature-pressure $(T(P))$ profile formulation from \cite{MacDonald2018}, which was developed to study the reflectance spectra of cool giant planets (Figure \ref{fig:tpprofiles}). Because \cite{MacDonald2018} computed a large grid of models, they developed parametrically fit T(P) profiles to avoid the computational cost of calculating each model in full radiative equilibrium. They used nested sampling to fit this parametric form to the self-consistent radiative–convective equilibrium models of \cite{Fortney2008}. 
The \cite{MacDonald2018} formulation is $T^4(P) = T_0^4 + T_{deep}^4(P/1000~\text{bar})$ where $T_0$ encodes the high altitude ($\leq 10^{-3}$) isotherm and $T_{deep}$ encodes the temperature at 1000 bar. Both $T_0$ and $T_{deep}$ are functions of $T_{\text{eff}}$, metallicity, and gravity. 
\cite{MacDonald2018} found that these profiles best reproduce the self-consistent \cite{Fortney2008} T(P) profiles of planets with $T_{\text{eff}}$ between 150 and 300 K.

Both Jupiter and the colder, self-consistent models show a high altitude thermal inversion that these parametric models do not reproduce, and this inversion can generate multiple cloud decks. However, cloud decks produced from this inversion tend to be optically thin \citep{MacDonald2018} and therefore we neglect them here.
\cite{Batalha2018} also computed a model grid in self-consistent radiative equilibrium for cool, giant planets as would be targeted with Roman CGI. They note that their $T(P)$ profiles are in agreement with the parametrically computed $T(P)$ profiles in \cite{MacDonald2018}. 
We compute equilibrium chemistry from the Sonora Bobcat model grid \citep{SonoraBobcat} based on this parametric $T(P)$ profile. For $\epsilon$ Eri b and $\upsilon$ And d we assume a Jupiter-like metallicity of log[M/H] = 0.5 ($\sim$ 3x solar), and for 14 Her b we assume a higher metallicity of log[M/H] = 1.0 (10x solar) in accordance with its host star's higher metallicity. 

We model various intrinsic temperatures as well. Planetary intrinsic temperature $T_{int}$ is a measure of the internal heat flow delivered from the deep interior of the planet as it cools over time. For an isolated brown dwarf $T_{\rm int} = T_{\rm eff}$ and the total emitted flux is $4\pi R^2\sigma T_{\rm int}^4$. For an irradiated giant planet the effective temperature emitted by the planet is the sum of the absorbed solar radiation and this internal heat flow. Planetary evolution models, such as Sonora Bobcat \citep{SonoraBobcat}, Diamondback \citep{Morley24}, and Flameskimmer \citep{Mang26}, tabulate $T_{int}$ as a function of age and mass, although a more complete approach would be to evolve irradiated planets as has been done for solar system giants and some exoplanets \citep[e.g.,][]{Fortney2008}. Here we assume $T_{int}$ based on the exoplanet mass and system age. Roughly $T_{\rm eff}^4 = T_{\rm int} + T_{\rm eq}^4$ where $T_{\rm eq}$ is the equilibrium temperature for an assumed Bond albedo $A_B$ = 0.3 (representing reflection from gas opacity).

\subsection{Clouds}\label{subsec:clouds}
We model clouds with \texttt{Virga} \citep{virga}, which implements the methods of \cite{AckermanMarley2001}. We allow \texttt{Virga} to consider H$_2$O, NH$_3$, and the salts KCl and ZnS as condensible species where the pressure of that species exceeds the vapor pressure $P(T)X_{v,i} \geq P_{\text{vap},i}(T)$. In the \cite{AckermanMarley2001} framework, the vertical distribution of condensates is set by a balance between the upward turbulent mixing of condensates and vapor and the downward sedimentation of condensed particles:
\begin{equation}
    K_{zz}\frac{\partial q_t}{\partial z} + f_{\text{sed}}\, w_* q_c = 0,
    \label{eq:ackerman}
\end{equation}
where $q_t = q_v + q_c$ is the total (vapor plus condensate) mixing ratio of a condensing species and $q_c$ is the condensate mixing ratio. $w_* = K_{zz}/L$ is the characteristic mixing velocity, where $K_{zz}$ is the vertical eddy diffusion coefficient \citep[which we set here to a constant 10$^7$ cm$^2$s$^{-1}$,][]{Yang26}, and $L$ is the mixing length of order the atmospheric scale height. The sedimentation efficiency $f_{\text{sed}}$ is the ratio of the mass-weighted particle fall speed to the mixing velocity $w_*$, so it describes how quickly particles rain out of the cloud relative to how vigorously they are lofted. Because the particle size distribution is also tied to this balance, $f_{\text{sed}}$ controls both the vertical extent of the cloud and the particle sizes. Larger $f_{\text{sed}}$ values produce thinner, more vertically compact clouds with larger particle sizes, and lower $f_{\text{sed}}$ values produce extended, thicker cloud decks with smaller particles. We assume a log-normal particle size distribution with geometric standard deviation $\sigma$ = 2. 
Jupiter's reflected light spectrum is fit best with $f_{\text{sed}}$ = 3 \citep{AckermanMarley2001, Cahoy2010}. In these models, we consider $f_{\text{sed}}$ = [3, 6] to span the typical values of Jupiter and brown dwarfs. $f_{\text{sed}}$ values less than 1 are typically associated with the highly irradiated, large scale-height atmospheres of hot Jupiter exoplanets \citep{Morley2013, Grant23, Chubb26}.

%\begin{table*}[ht]
%\centering
%\caption{Model grid parameters for each planet.}
%\label{tab:grid_params}
%\begin{tabular}{l c c c c c c }
%\hline\hline
%Planet & $\alpha$ & $d^{a}$ & $f_{\rm sed}$ & $\log[{\rm M/H}]$ & $T_{\rm int}$ & $M_p$  \\
%       & (deg) & (AU) & & dex & (K) & ($M_{J}$) \\
%\hline
%$\epsilon$~Eri~b    & 50 & 3.5  & 0, 3, 6 & 0.5 & 150, 200, 300 & 1.0, 1.3$^{b}$   \\
%$\upsilon$~And~d & 95 & 2.2  & 0, 3, 6 &  0.5 & 150, 200, 300 & 4.0, 10.25$^{c}$\\
%14~Her~b          & 62 & 3.44 & 0, 3, 6 & 0.5 & 150, 200, 300 & 7.1, 8.9$^{d}$ \\
%\hline
%\end{tabular}

%\vspace{4pt}
%\begin{minipage}{0.9\textwidth}
%\footnotesize
%$^{a}$ Predicted planet--star separation at the time of the Roman CGI observation \citep{DoO26}.\\
%$^{b}$ $\epsilon$~Eri~b: 1.0 $M_{J}$ via \cite{Thompson2025}, 1.3 $M_{J}$ via orbital fits including Gaia DR4.\\
%$^{c}$ $\upsilon$~And~d:  10.25 $M_{J}$ via \cite{2010ApJ...715.1203M}, 4.0 $M_{J}$ via orbital fits including Gaia DR4 \citep{GaiaCollab2026}.\\
%$^{d}$ 14~Her~b: 7.1 $M_{J}$ via orbital fits including Gaia DR4 \citep{GaiaCollab2026}, 8.9 $M_{J}$ via \cite{2025ApJ...988L..18B}.
%\end{minipage}
%\end{table*}

\subsection{Reflected Light Model}
To model the spectra of these planets in reflected light, we use \texttt{PICASO} \citep{picaso}. The framework used in \texttt{PICASO} was originally created for solar system objects \citep[Titan and Uranus,][]{McKay1989, Marley1999}, and was later extended to exoplanets \citep{Marley99, Cahoy2010}. Although \texttt{PICASO} was originally designed for reflected light, it has since been used in many transmission and emission studies \citep[e.g., with JWST,][]{JWSTERS_FirstLook}. This reflects the fact that for the past 30 years, most exoplanet atmospheric data have come from transmission and emission studies of hot Jupiters and close-in transiting planets. 

We generate models using the parameters listed in Table \ref{tab:target_params}. We generate models for dynamical fits with and without Gaia DR4 astrometry data. The masses without Gaia DR4 data represent our assumptions during observation planning, as Gaia DR4 was not available during this time. We compute the flux contrast $F_p/F_s$, where $F_p$ is the flux from the planet and $F_s$ is the flux from the star, with the stellar spectra taken from the \cite{CK04} database. We compute spectra at non-zero phase angles, as was first done within this framework by \cite{Cahoy2010}. \texttt{PICASO} uses the methodology described in \cite{Adams2022} in computing the Chebyshev–Gauss angles in a ``discoball'' like fashion by dividing the disk into a grid of facets. We use a resolution of 10$\times$10 angles (100 points total), as recommended by \cite{Adams2022}. We compute spectra at the phase angle predicted at time of Roman observations (listed in Table \ref{tab:band1_contrasts}). We create models with various intrinsic temperatures $T_{int}$ and $f_{\text{sed}}$. For each planet, we also compute models at two masses: one from orbital solutions without Gaia DR4 data and one from solutions that include them. All three systems are older than at least 1 Gyr, so we maintain the radius at 1 R$_J$ for each \citep{Burrows2001}.

We then compute a Band 1 flux at 0.575 $\mu$m with a 10$\%$ bandwidth \citep{Bailey23}. We additionally compute the Band 4 flux at 0.825 $\mu$m, also with a 10$\%$ bandwidth, although such observations are still in the planning phase. In the case of a detection, we assume a signal-to-noise ratio (SNR) of 5 and assume an idealized uncertainity of $\sigma$ = ($F_p/F_s$)/SNR. We use this simple error budget due to ongoing evaluation of Coronagraph performance metrics. %Based on the error budget calculated for the Coronagraph model in \cite{Nemati23}, the flux ratio noise will be approximately 0.4 parts per billion in the middle of the Band 1 NFOV, which translates to an error of $\sim 8\%$ for a flux ratio of $5\times 10^{-9}$.
In addition, we assume any exozodiacal dust has already been accounted for and subtracted out.

\section{Results}\label{results}

\begin{table*}
\centering
\footnotesize
\caption{Adopted stellar and orbital parameters and model grid parameters for $\epsilon$~Eri~b, $\upsilon$~And~d, and 14~Her~b. Grid values centered across all three columns are common to every planet.}
\label{tab:target_params}
\label{tab:grid_params}
\begin{tabular}{l c c c}
\hline\hline
Parameter & $\epsilon$~Eri~b & $\upsilon$~And~d & 14~Her~b \\
\hline
\multicolumn{4}{c}{\textit{Stellar parameters}$^{a}$} \\
\hline
$R_\star$ ($R_\odot$)         & 0.7553  & 1.636 & 1.002 \\
$\log g_\star$ (cgs)          & 4.61    & 4.07  & 4.39  \\
$T_{\rm eff,\star}$ (K)       & 5065    & 6105  & 5280  \\
$[{\rm M/H}]_\star$ (dex)     & $-0.05$ & 0.101 & 0.4   \\
\hline
\multicolumn{4}{c}{\textit{Orbital parameters}} \\
\hline
$a$ (AU)                      & 3.5$^{b}$  & 2.6$^{c}$  & 2.8$^{d}$  \\
$e$                           & 0.06$^{b}$ & 0.31$^{c}$ & 0.36$^{d}$ \\
\hline
\multicolumn{4}{c}{\textit{Model grid parameters}} \\
\hline
$\alpha$ (deg)                & 50   & 95   & 62   \\
$d$ (AU)$^{e}$                & 3.5  & 2.2  & 3.44 \\
$M_p$ ($M_{J}$)               & 1.0$^{b}$, 1.3$^{f}$ & 4.0$^{f}$, 10.25$^{g}$ & 7.1$^{f}$, 8.9$^{d}$ \\
$f_{\rm sed}$                 & \multicolumn{3}{c}{0, 3, 6} \\
$\log[{\rm M/H}]$ (dex)       & \multicolumn{2}{c}{0.5}  & 1.0\\
$K_{zz}$    & \multicolumn{3}{c}{10$^{-7}$} \\
$T_{\rm int}$ (K)             & \multicolumn{3}{c}{150, 200, 300} \\
\hline
\end{tabular}

\vspace{4pt}
$^{a}$ All stellar parameters are from the TESS Input Catalog version 8 \citep[TICv8;][]{2019AJ....158..138S}.\\
$^{b}$ \cite{Thompson2025}.
$^{c}$ \cite{Harada25}.
$^{d}$ \cite{2025ApJ...988L..18B}.\\
$^{e}$ Predicted planet--star separation at the time of the Roman CGI observation \citep{DoO26}.\\
$^{f}$ Orbital fits including Gaia DR4 \citep{GaiaCollab2026}.
$^{g}$ \cite{2010ApJ...715.1203M}.
\end{table*}

\begin{deluxetable*}{cc|cc|cc|cc}
\tabletypesize{\small}
\tablecaption{Band 1 (0.575\,$\mu$m) planet--star flux contrasts $F_p/F_s$ for each planet and mass $M_p$ at log[M/H] $= 0.5$ ($3\times$ solar). Bolded values indicate flux contrasts above the predicted optimistic contrast limit, which is $3\times10^{-9}$, $4\times10^{-9}$, and $5\times10^{-9}$ for $\epsilon$ Eri b, $\upsilon$ And d, and 14 Her b, respectively.\label{tab:band1_contrasts}}
\tablewidth{0pt}
\tablehead{
\colhead{} & \multicolumn{1}{c|}{} &
\multicolumn{2}{c|}{$\epsilon$ Eri b ($\alpha = 50^\circ$)\tablenotemark{b}} &
\multicolumn{2}{c|}{$\upsilon$ And d ($\alpha = 95^\circ$)\tablenotemark{b}} &
\multicolumn{2}{c}{14 Her b ($\alpha = 62^\circ$)\tablenotemark{b}} \\
\cline{3-4} \cline{5-6} \cline{7-8}
\colhead{$T_{\rm int}$} & \multicolumn{1}{c|}{$f_{\rm sed}$\tablenotemark{a}} &
\colhead{$1.0\,M_J$} & \multicolumn{1}{c|}{$1.3\,M_J$} &
\colhead{$10.25\,M_J$} & \multicolumn{1}{c|}{$4.0\,M_J$} &
\colhead{$7.1\,M_J$} & \colhead{$8.9\,M_J$} \\
\colhead{(K)} & \multicolumn{1}{c|}{} &
\colhead{($10^{-9}$)} & \multicolumn{1}{c|}{($10^{-9}$)} &
\colhead{($10^{-9}$)} & \multicolumn{1}{c|}{($10^{-9}$)} &
\colhead{($10^{-9}$)} & \colhead{($10^{-9}$)}
}
\startdata
150 & 3 & $\mathbf{8.54 \pm 1.71}$ & $\mathbf{8.61 \pm 1.72}$ & $\mathbf{4.79 \pm 0.96}$ & $\mathbf{5.23 \pm 1.05}$ & $\mathbf{6.70 \pm 1.34}$ & $\mathbf{6.62 \pm 1.32}$ \\
 & 6 & $\mathbf{8.23 \pm 1.65}$ & $\mathbf{8.44 \pm 1.69}$ & $3.00 \pm 0.60$ & $3.28 \pm 0.66$ & $\mathbf{5.87 \pm 1.17}$ & $\mathbf{5.69 \pm 1.14}$ \\
 & 0 & $\mathbf{3.55 \pm 0.71}$ & $\mathbf{3.46 \pm 0.69}$ & $1.83 \pm 0.37$ & $1.83 \pm 0.37$ & $2.29 \pm 0.46$ & $2.11 \pm 0.42$ \\
\hline
200 & 3 & $\mathbf{7.57 \pm 1.51}$ & $\mathbf{4.28 \pm 0.86}$ & $2.78 \pm 0.56$ & $1.67 \pm 0.33$$^*$ & $\mathbf{5.94 \pm 1.19}$ & $\mathbf{5.89 \pm 1.18}$ \\
 & 6 & $\mathbf{5.79 \pm 1.16}$ & $2.37 \pm 0.47$ & $1.59 \pm 0.32$ & $1.67 \pm 0.33$$^*$ & $4.30 \pm 0.86$ & $4.22 \pm 0.84$ \\
 & 0 & $2.63 \pm 0.53$ & $1.30 \pm 0.26$ & $1.16 \pm 0.23$ & $1.67 \pm 0.33$ & $1.64 \pm 0.33$ & $1.56 \pm 0.31$ \\
\hline
300 & 3 & $2.06 \pm 0.41$$^*$ & $0.58 \pm 0.12$$^*$ & $0.92 \pm 0.18$$^*$ & $1.36 \pm 0.27$$^*$ & $0.89 \pm 0.18$$^*$ & $0.81 \pm 0.16$$^*$ \\
 & 6 & $2.06 \pm 0.41$$^*$ & $1.08 \pm 0.22$ & $0.92 \pm 0.18$$^*$ & $2.22 \pm 0.44$ & $0.89 \pm 0.18$$^*$ & $0.81 \pm 0.16$$^*$ \\
 & 0 & $2.06 \pm 0.41$ & $0.58 \pm 0.12$ & $0.92 \pm 0.18$ & $1.36 \pm 0.27$ & $0.89 \pm 0.18$ & $0.81 \pm 0.16$ \\
\enddata
\tablenotetext{a}{$f_{\rm sed} = 0$ denotes the cloud-free model.}
\tablenotetext{b}{Uncertainties assume SNR $= 5$ in Band 1, i.e.\ $\sigma = (F_p/F_s)/5$.}
\tablenotetext{*}{No cloud formation occurring.}
\end{deluxetable*}

\begin{figure}[h]
\centering
\begin{subfigure}[t]{0.49\linewidth}
    \centering
    \includegraphics[width=\linewidth]{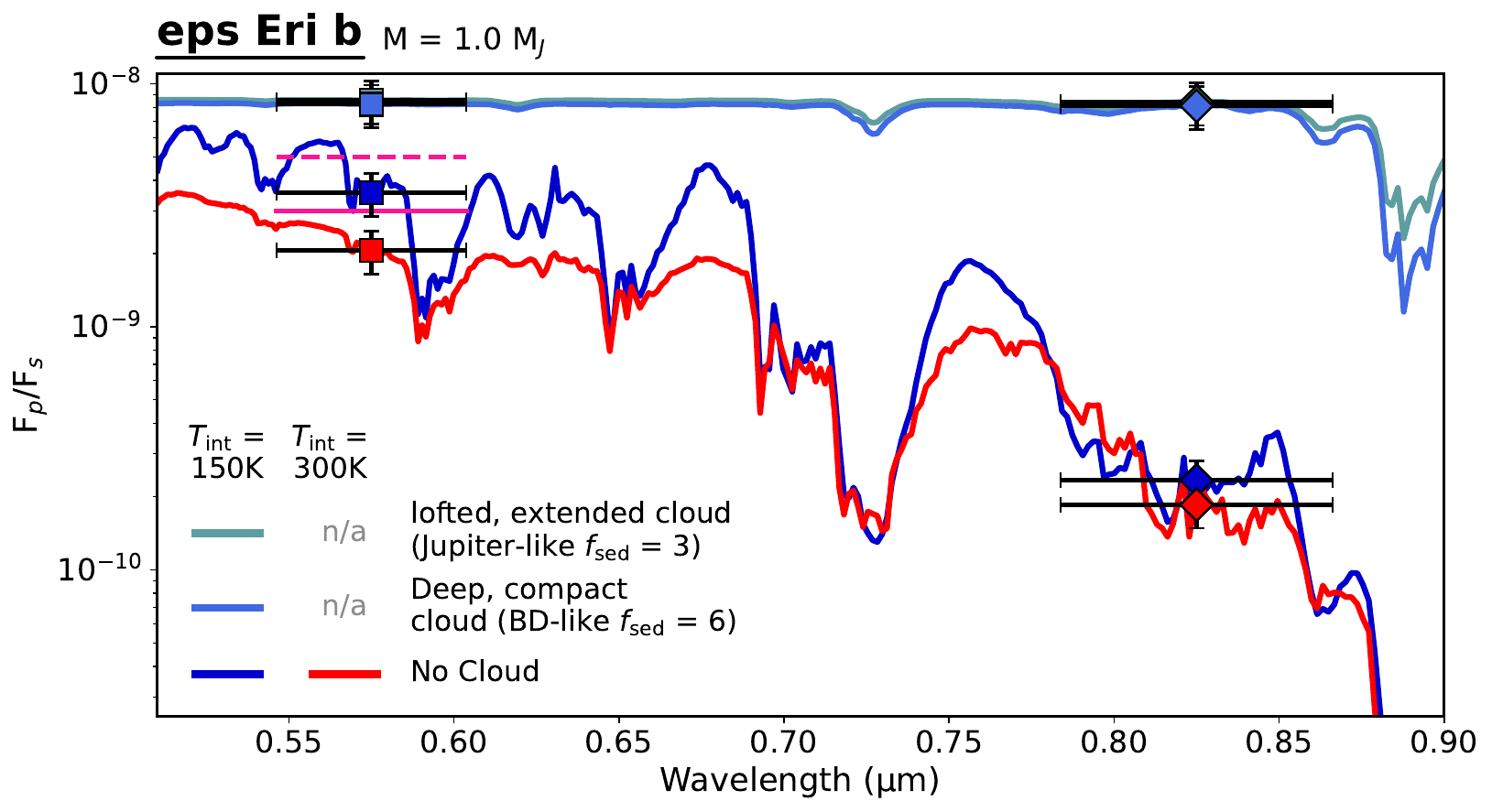}
    \label{fig:epserib_1mj}
\end{subfigure}
\hfill
\begin{subfigure}[t]{0.49\linewidth}
    \centering
    \includegraphics[width=\linewidth]{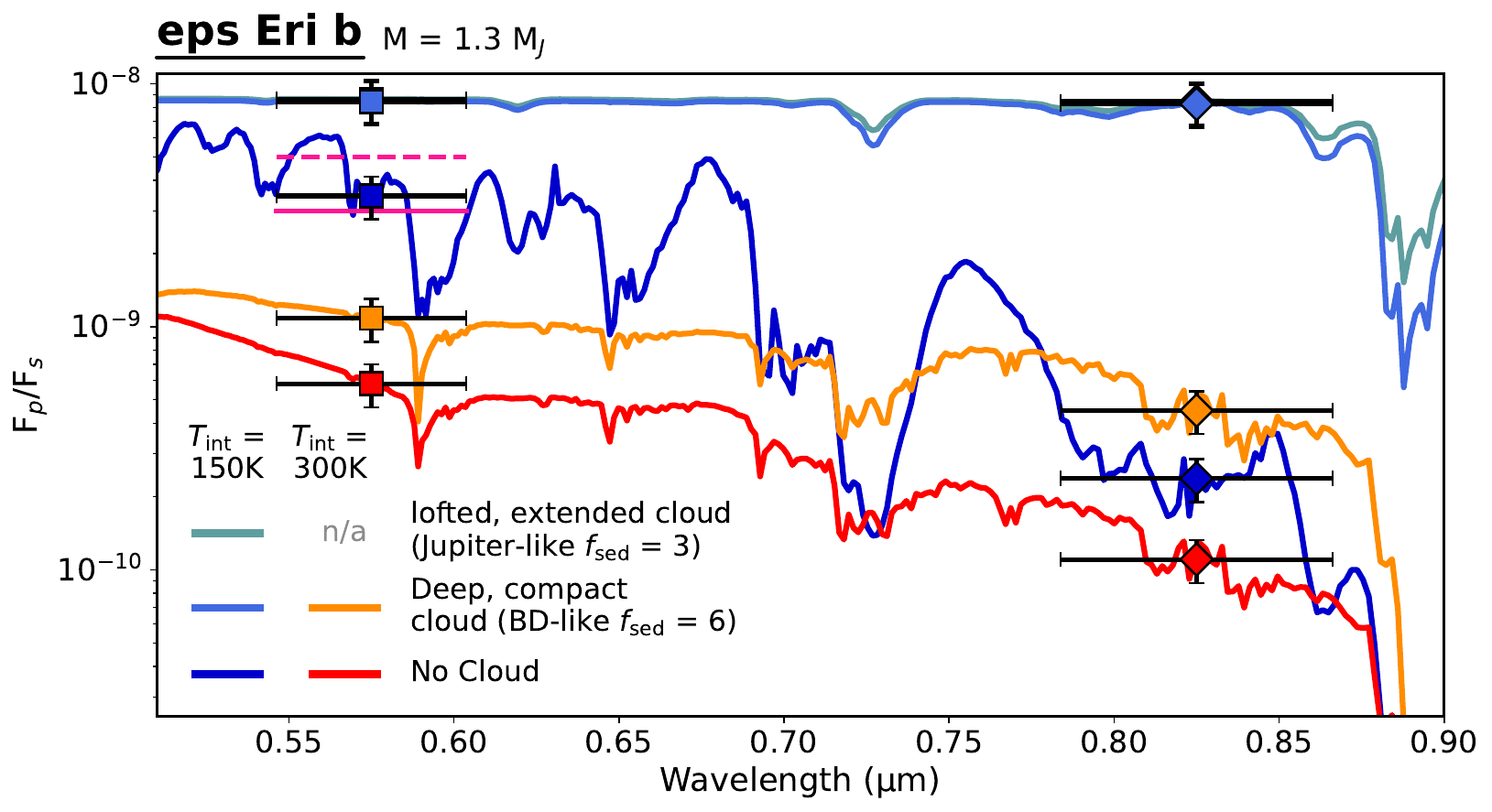}
    \label{fig:epserib_13mj}
\end{subfigure}

\vspace{0.3cm}
\begin{subfigure}[t]{0.49\linewidth}
    \centering
    \includegraphics[width=\linewidth]{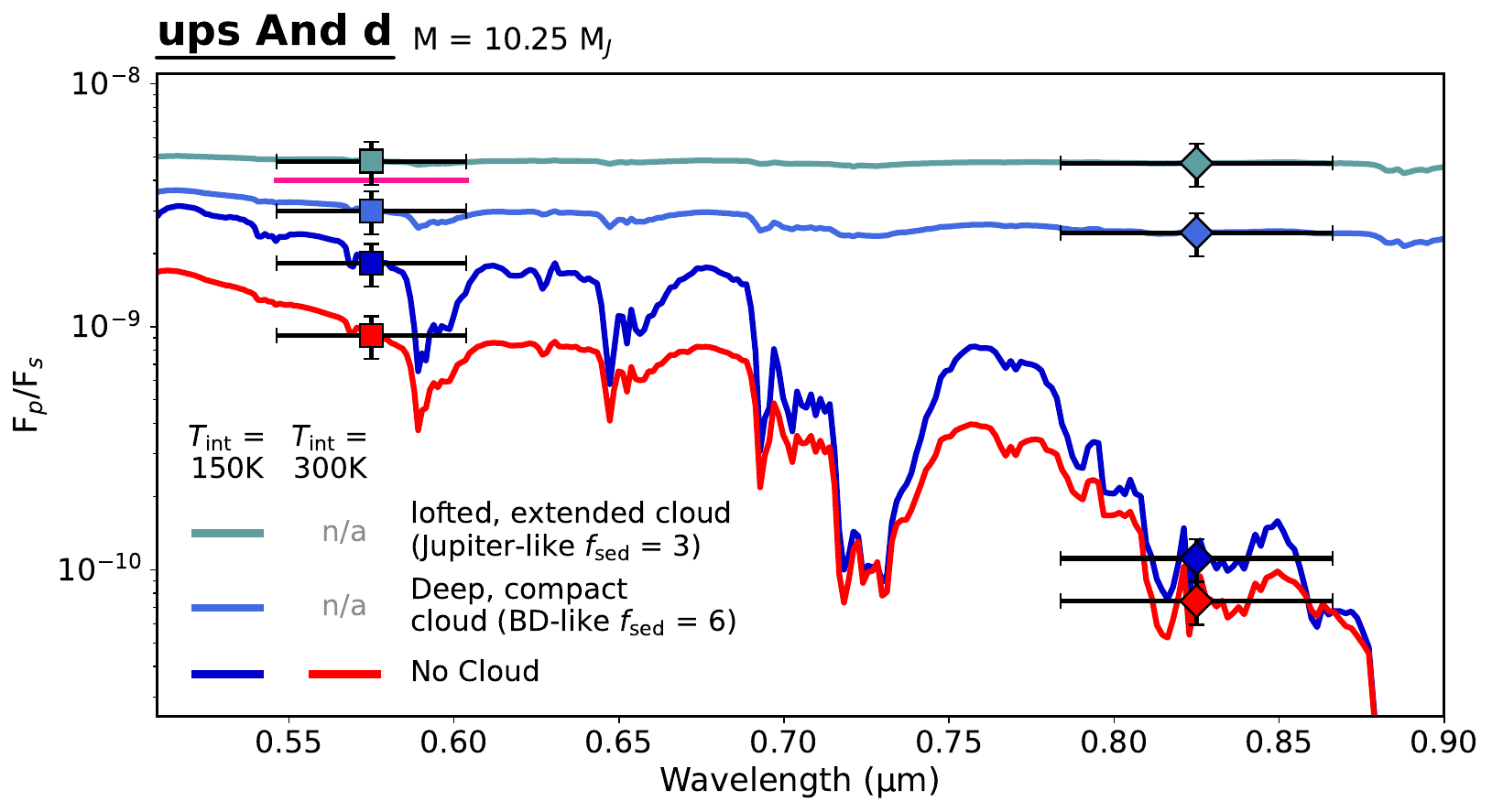}
    \label{fig:upsAndd_10mj}
\end{subfigure}
\hfill
\begin{subfigure}[t]{0.49\linewidth}
    \centering
    \includegraphics[width=\linewidth]{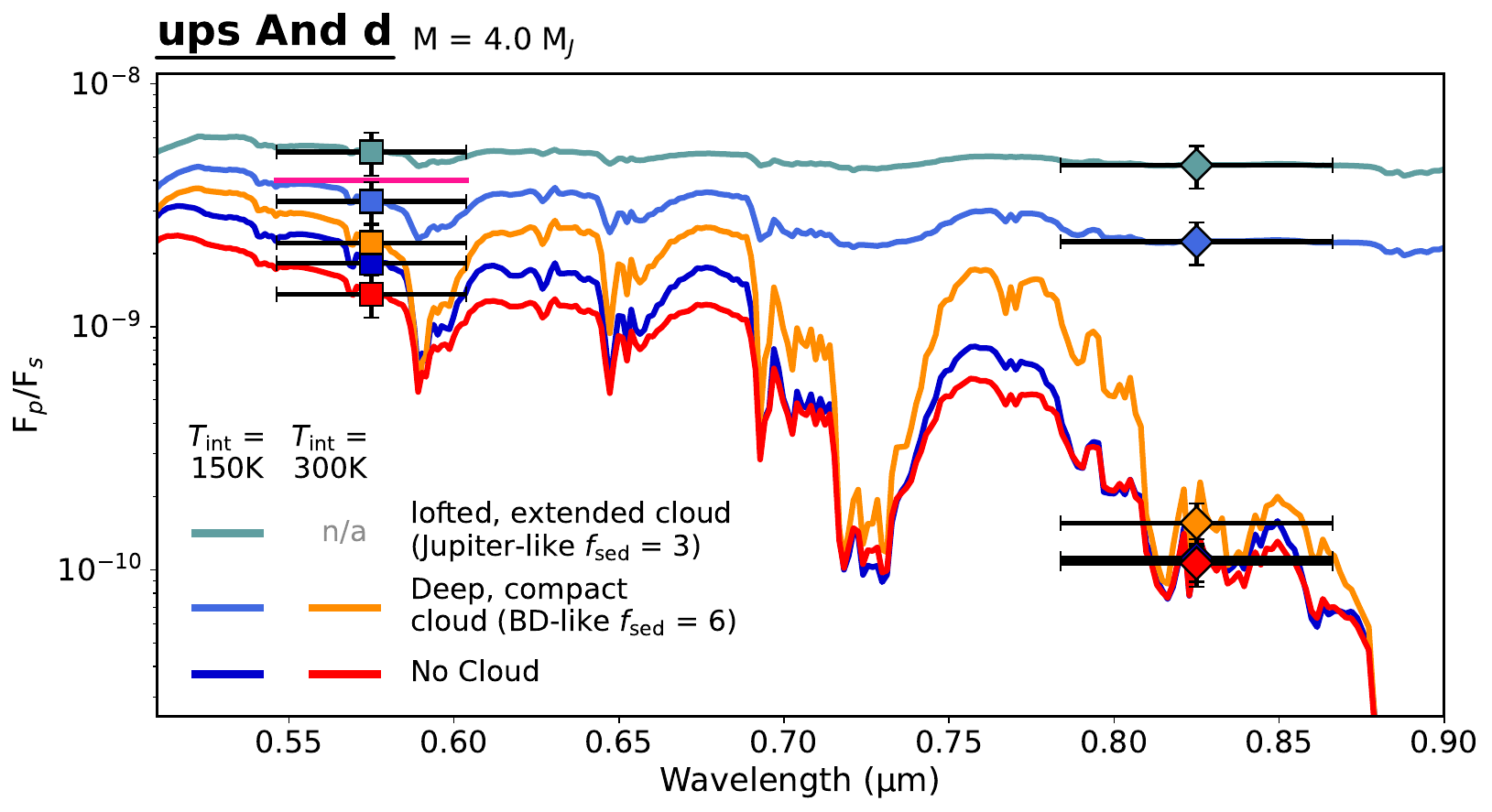}
    \label{fig:upsAndd_4mj}
\end{subfigure}

\vspace{0.3cm}
\begin{subfigure}[t]{0.49\linewidth}
    \centering
    \includegraphics[width=\linewidth]{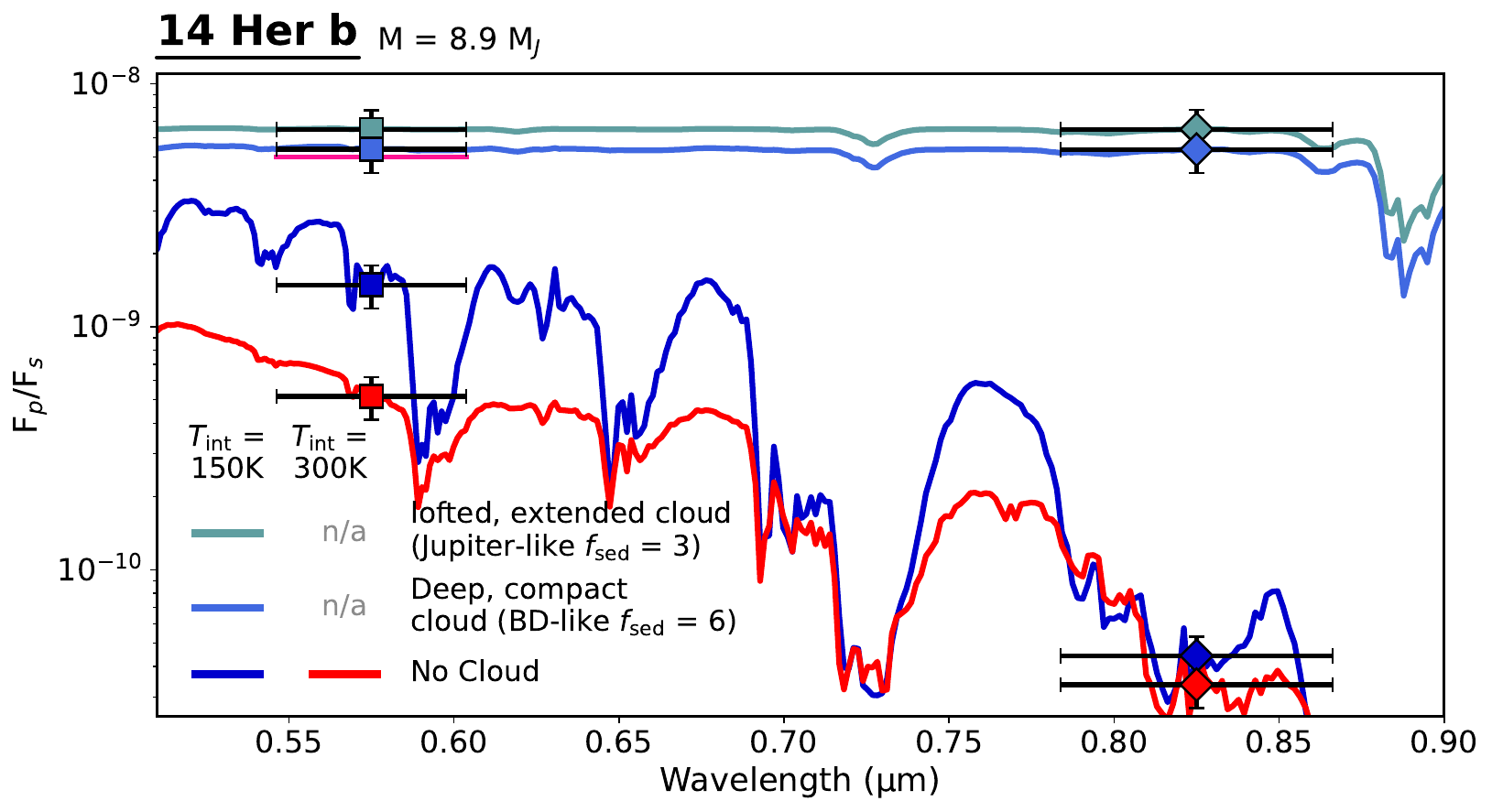}
    \label{fig:14herb_8mj}
\end{subfigure}
\hfill
\begin{subfigure}[t]{0.49\linewidth}
    \centering
    \includegraphics[width=\linewidth]{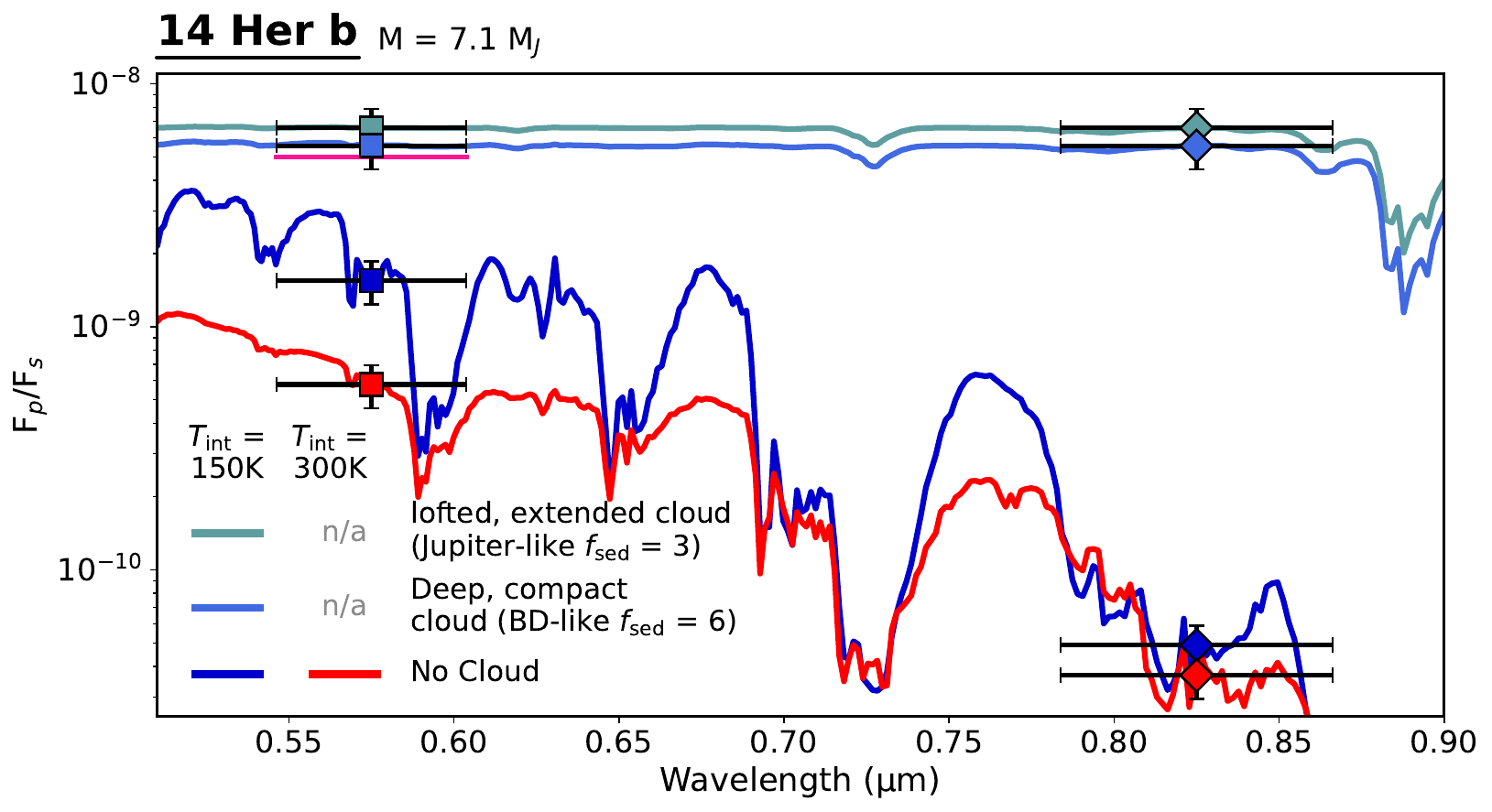}
    \label{fig:14herb_7mj}
\end{subfigure}
\caption{Simulated $F_p/F_s$ spectra for $\epsilon$ Eri b (top), $\upsilon$ And d (middle), and 14 Her b (bottom) in visible wavelengths. For each planet, the spectra on the left are using the best estimate masses pre-Gaia DR4 (which were the best estimates available during observation planning) and on the right are the estimated masses including Gaia DR4 data. Band 1 is denoted at 575nm with a square marker and Band 4 is denoted at 825nm with a diamond marker. In pink horizontal markers, we denote the Band 1 predicted optimistic (solid) and conservative (dashed) contrast limits per planet (conservative limit is above $10^{-8}$ for $\upsilon$ And d and 14 Her b).These spectra were simulated at the predicted orbital separation and phase angle at time of observation with Roman (see Table~\ref{tab:grid_params}), $\sim$3x solar metallicity, and a radius of 1 $R_J$. ``n/a'' denotes cases where clouds do not form and are effectively the same as the no cloud case. %Takeaway: At a mass of 10.25 $M_J$, $\upsilon$ And d will be cloud-free for high internal temperatures (300K), which would be more likely at higher masses based on evolutionary models. At a mass of 4.0 $M_J$, $\upsilon$ And d can sustain a cloud deck despite higher internal temperature. In either mass case, a lower internal temperature is favorable for forming cloud decks that increase the planet's brightness.
}
\label{fig:upsAndd_masses}
\end{figure}
We calculate the Band 1 flux at 0.575 $\mu$m for all three planets and report them in Table \ref{tab:band1_contrasts} and Fig.~\ref{fig:upsAndd_masses} for each combination of intrinsic temperature $T_{int}$, $f_{\rm sed}$, and mass. We find that all flux contrasts fall below 10$^{-8}$. The brightest case is $\epsilon$ Eri b with $T_{int}$ = 150K and lofted, extended water clouds (Jupiter-like $f_{\rm sed}$ = 3) for which $F_p/F_s = 8.61\pm 1.72\times 10^{-9}$. Water can condense into massive, highly reflective cloud decks (due to the sheer abundance of water vapor available in these atmospheres and water ice's high refractive indices in optical wavelengths), and the effective temperature of $\epsilon$ Eri b is well within the temperature range in which water clouds form.  
Models containing clouds are brighter than their corresponding cloud-free models. Under our \texttt{Virga} modeling framework, the formation of clouds depends on whether the $T(P)$ profile crosses a condensation curve. For 14 Her b, the change in gravity from using different mass solutions did not affect whether or not the $T(P)$ profile crosses a condensation curve. For $\epsilon$ Eri b, however, the larger mass derived from Gaia DR4 ($M_p$ = 1.3 $M_J$) along with a high $T_{int}$ = 300 K makes the planet hot enough for the presence of  deep, compact ($f_{\rm sed}$ = 6) KCl and ZnS clouds. For $\upsilon$ And d at 4.0 $M_J$ with $T_{int}$ = 200 K (not shown in Figure \ref{fig:tpprofiles}) the $T(P)$ profile lies between the condensation lines of H$_2$O and the salts KCl and ZnS. Therefore, no clouds form in any case of $f_{\rm sed}$ and the planet is effectively cloud-free. At $T_{int}$ =  300 K, $\upsilon$ And d at 4.0 $M_J$, like $\epsilon$ Eri b, is hot enough to form deep KCl and ZnS clouds, which raises the contrasts but not nearly as much as a water cloud.

For each planet, we adopt two contrast limits: a conservative contrast limit based on the TVAC testing results and post-processing, and an optimistic contrast limit based on simulations of the instrument design \citep{Savransky26, DoO26}. Predicting contrast limits is complicated and depends on many factors, including the integration time of the observation and where the planet is relative to the inner and outer working angles. We note that all these planets will be near the edges of the field of view \citep{DoO26}, and the true contrast limits will not be known until after observations occur. Therefore, we reiterate that these adopted contrast limits are theoretical.
\subsection{$\epsilon$ Eri b}
For $\epsilon$ Eri b on the outer edge of the WFOV, we adopt the $5\times 10^{-9}$ as the conservative contrast limit and $3\times 10^{-9}$ as the optimistic contrast limit.  
Under the optimistic limit, we could detect the cloud-free cases at $T_{int}$ = 150 K for both masses, all cloudy cases at 150 K, and all cloudy cases at 200 K except the 1.3$ M_J$, $f_{\rm sed}$ = 6 case. 
Under the conservative limit, we could still detect all cloudy cases for $T_{int}$ = 150 K, but at 200 K, detections would only be possible for the lower mass 1.0$ M_J$ case.
The cloudy 1.3$ M_J$ cases at 200 K and all cloud-free cases fall below the conservative limit. Even under the optimistic limit, we would be unable to detect the cloud-free cases at 200 K, the cloudy 1.3$ M_J$, $f_{\rm sed}$ = 6 at 200 K, or any of the $T_{int}$ = 300 K scenarios. Most of the $T_{int}$ = 300 K scenarios are consistent with a cloud-free atmosphere, and while deep KCl and ZnS clouds are possible (1.3$ M_J$, $f_{\rm sed}$ = 6), they would not be detectable either. 

A detection would not necessarily identify a unique model, as there are degeneracies between cloud properties and intrinsic temperature. For example, while detecting a cloud-free atmosphere is possible for $T_{int}$ = 150 K at the optimistic contrast limit, we would not be able to significantly disentangle this model from a cloudy scenario with $T_{int}$ = 200 K. 

If a detection is consistent with the presence of clouds, we would likely not be able to discern the vertical extent of the clouds (i.e. differentiate between $f_{\rm sed}$ models) since models with different $f_{\rm sed}$ differ by $\sim$0.1--2 $\times 10^{-9}$, and are thus consistent with each other at SNR = 5. 
A non-detection with the optimistic contrast limit, assuming the planet was in the field of view, would point to a higher than predicted intrinsic temperature ($T_{int} \geq 300K$) or a lack of water clouds with $T_{int} \sim$  200K. A high intrinsic temperature may imply that the system is younger than the most recent gyrochronology analyses suggest \citep{Sanghi2026}, however this is unlikely because even at a system age of 0.5 Gyr, evolutionary models would only predict the planet's intrinsic temperature to be $\sim 230K$ \citep[vs. the predicted $T_{int} \sim 175K$ for a system age of 1.1 Gyr,][]{Mang26}. 

\subsection{$\upsilon$ And d}
For $\upsilon$ And d on the inner edge of the NFOV, we adopt $1.3\times 10^{-8}$ as the conservative contrast limit and $4\times 10^{-9}$ as the optimistic contrast limit. In the case of the conservative contrast limit, there are no scenarios we modeled that would be detectable at this contrast. At this contrast limit, a non-detection would be uninformative in assessing the atmosphere for this range of parameters modeled.  
The only scenario above the optimistic contrast limit is the case of water clouds for a vertically extended, Jupiter-like $f_{\rm sed}$ = 3 with $T_{int}$ = 150 K for both mass solutions. No other model would be bright enough to detect above this limit. A non-detection at the optimistic contrast limit would indicate the planet likely has an intrinsic temperature hotter than 150K. This is consistent with evolutionary models \citep{Mang26}, which predict $T_{int} \sim 225$ K and $T_{int} \sim 370$ K for masses of 4.0 $M_J$ and 10.25 $M_J$ respectively. 
Regardless of $T_{int}$, a non-detection would not rule out the presence of water clouds, as they appear for scenarios of $T_{int} = 150$ K and $200$ K, just not above the optimistic contrast limit.

\subsection{14 Her b}
For 14 Her b on the inner edge of the NFOV, we adopt $1.4\times 10^{-8}$ as the conservative limit and $5\times 10^{-9}$ as the optimistic limit. 
As with $\upsilon$ And d, there are no modeled scenarios that would be detectable at the conservative contrast limit. 
In the optimistic limit, we would be able to detect cloudy atmospheres for $T_{int}$ = 150 K and in some cases for $T_{int}$ = 200 K ($f_{\rm sed}$ = 3). We would not be able to detect a cloud-free atmosphere regardless of intrinsic temperature, which, based on evolutionary models \citep{Mang26}, would be between $T_{int}$ $\sim$ 275 K--310 K for these masses. Therefore, a detection of the planet at SNR = 5 would imply the existence of water clouds, but a non-detection would not rule out clouds. These results hold true regardless of whether 14 Her b has a mass of 8.9 $M_J$ \citep{2025ApJ...988L..18B} or 7.1 $M_J$ \citep{GaiaCollab2026}.

\section{Discussion}\label{discussion}
\subsection{Detection Caveats}
Planet flux contrast is only one factor in whether these targets will be detected. Each planet must also fall within the Coronagraph's field of view, and therefore a planet brighter than the adopted contrast limits could still go undetected. All the planets will be near the inner or outer edge of their respective fields of view \citep[$\epsilon$ Eri b on the outer edge of the WFOV and $\upsilon$ And d and 14 Her b on the inner edge of the NFOV]{DoO26}. While Gaia DR4 leaves our assumed orbital fits mainly intact, only 14 Her b seems to be confidently within the Coronagraph's working angles at the time of observation (for 95$\%$ of the sky position draws). In addition, the Coronagraph performance is expected to be different at the working angle edges than in the middle of the field of view, which introduces more uncertainties into the Coronagraph's achievable flux contrasts on these targets. 

\subsection{Intricacies in Planetary Parameter Assumptions}
We considered various intrinsic temperatures in these models, and temperature and gravity are known to be highly degenerate. A low surface gravity will loft clouds higher into the atmosphere of a planet, but a high intrinsic temperature will also push cloud formation higher into the atmosphere due to both more vigorous mixing as well as a shift in the saturation vapor pressure. We are able to determine the masses of these planets dynamically with combined RV and astrometry, and therefore with fixed radius of 1 $R_J$, the mass solution we choose determines the surface gravity. 
Previous models for $\epsilon$ Eri b, considered radii of 0.9 R$_J$ and 1.1 R$_J$ \citep{Sanghi2026}. If $\epsilon$ Eri b had an inflated radius of 1.1 R$_J$, its surface gravity could be as low as 20.5 m/s$^2$. With the higher DR4 mass of 1.3 M$_J$ and a small radius of 0.9 R$_J$, its surface gravity could be as high as 39.7 m/s$^2$. Because radius is unknown and mass depends on which orbital fit is assumed, we do not vary radius and instead use $T_{int}$ as the tuning factor that determines if clouds form and at what altitude. For a given mass, we can estimate the intrinsic temperature using evolutionary models, but such an estimate also relies on knowing the age of the system \citep{Burrows2001, Mang26}, which introduces additional uncertainties. We also note that a lower intrinsic temperature does not automatically mean clouds will be present and the planet will be brighter. 

%In this way, we can use $T_{int}$ as a tuning factor to explore a range of reasonable atmospheric scenarios given uncertainty in system ages, masses, and evolutionary models. 
In some of the $T_{int}$ = 300 K models, the planet is hot enough to form deep KCl and ZnS clouds which raises the planet's brightness above the cloud-free model. However, KCl and ZnS clouds are nowhere near as massive or as bright as the water clouds that would form at lower temperatures. 

We use a simplified assumption that water clouds will form where a $T(P)$ profile crosses the H$_2$O condensation curve. In reality, water clouds are known to be complicated to model due to issues with model convergence from cloud radiative feedback effects \citep[see][]{Morley14} as well as microphysical formation factors \citep[e.g.,][]{Guillot2020}. Future work will involve running atmospheric models for Roman targets in self-consistent radiative equilibrium, which will account for radiative feedback between the clouds and gas. 

Additionally, these planets could also potentially have photochemical hazes. \cite{Gao17} modeled sulfuric hazes from the photolysis of H$_2$S for planets with $T_{eq}$ = 250--700 K and found that haze can boost the reflectance of planets from 0.5--1.0 $\mu$m but can darken reflectance spectra significantly for wavelengths short of 0.4 $\mu$m. For a Band 1 observation, a \citet{Gao17}-like haze could brighten an otherwise clear atmosphere significantly. However, the haze composition that would form under these conditions is highly uncertain \citep[e.g.,][]{He2024,Drant2026}. A detailed consideration of the wide range of possible hazes, their optical properties, and their impact on the planet's spectrum is beyond the scope of this current work.
In addition to hazes, is also possible that we find the planets to be brighter than could be explained for a 1 R$_J$ planet at the phase angle given by orbital fits. In this case, a large ring system could provide the additional reflective area necessary \citep{Hasler26}.

\subsection{Prospects for Imaging in Band 4}
For cool giants in reflected light, photometry in Band 4 (0.825 $\mu$m) is often more scientifically informative than in Band 1 due to how strongly the flux in Band 4 varies with the presence of clouds (see Figure \ref{fig:upsAndd_masses}). However, the Roman Coronagraph was only required to reach flux contrasts of $10^{-7}$, putting the technology demonstration requirement well above both the design flux contrast limit and the flux contrasts of these cool giants in the absence of clouds. Therefore, we intend to image these planets first in Band 1, where their fluxes are generally brighter and will increase the chance of detection. Most of the cases presented in this work that would result in a Band 1 detection are cloudy, and therefore a follow-up in Band 4 may reveal more about the characteristics of the planets' clouds. 
$\epsilon$ Eri b is similarly bright in both Band 1 and Band 4, and therefore if there is a non-detection in Band 1, it is still possible to capture it in Band 4 (and, in fact, a detection in Band 4 may be easier due to its wider field of view). If we are able to image $\epsilon$ Eri b in Band 4 but not Band 1, it could have been that $\epsilon$ Eri b was simply outside of the field of view in Band 1 rather than having a contrast issue.
However, if we have non-detections for $\upsilon$ And d and 14 Her b that are consistent with high intrinsic temperature or cloud-free scenarios, a Band 4 follow-up would not be as informative because these planets are much fainter in this band and would likely result in another non-detection.

\section{Conclusions}\label{conclusions}
The Roman Coronagraph has the unique capabilities to probe the cool giant exoplanet phase space that has not been available for observation thus far due to their faint flux contrasts. However, as a technology demonstration, the Coronagraph has only been tested to reach its flux contrast requirement of $10^{-7}$, while its first semester targets have flux contrasts on the order of $10^{-9}$. Unknown on-sky Coronagraph performance, as well as orbital uncertainties, mean there is a chance we do not detect these planets. 
We find that: 
\begin{enumerate}
    \item \textbf{Detectability depends strongly on the presence of water clouds.} In almost all cases, a planet is only above both the conservative and optimistic flux contrast limit predictions if it has water clouds in the observable photosphere (above 100 bar as modeled here). While planets may have other cloud species (like KCl and ZnS), these are not reflective or abundant enough to brighten the planet above the contrast limit. 
    \item \textbf{$\epsilon$ Eri b has the most favorable RL photometry of the Roman Coronagraph's first semester targets,} assuming each planet lies within the working angles. At the conservative contrast limit, all cloudy scenarios with $T_{int}$ = 150 K are detectable, as are the cloudy scenarios with $T_{int}$ = 200 K for a mass of 1.0 $M_J$. The optimistic limit adds the cloud-free scenarios at 150K and the $f_{\rm sed}$  = 3 scenario at 200K for 1.3 $M_J$. In contrast, no modeled scenario for $\upsilon$ And d or 14 Her b is detectable at the conservative limit. At the optimistic limit, $\upsilon$ And d is detectable only with $f_{\rm sed}$  = 3 clouds at 150K, while 14 Her b is detectable with clouds at 150K or with $f_{\rm sed}$ = 3 clouds at 200K.
    
    \item \textbf{Detections are not guaranteed but a non-detection is not automatically uninformative.} A non-detection due to low flux contrast can rule out many possibilities for planet atmospheres, and can constrain the atmospheric phase space to inform future imaging attempts. A non-detection of $\epsilon$ Eri b at the optimistic limit would suggest a high intrinsic temperature, an absence of water clouds, or, for the higher mass, compact clouds at 200K, but if we believe the non-detection was because it was outside the field of view, a Band 4 detection is still possible. For the other two planets, a non-detection at the conservative limit would not constrain the modeled atmospheres. At the optimistic limit, it would disfavor only the detectable cloudy scenarios and would not rule out water clouds in general. In all cases, a non-detection could also result from the planet falling outside the working angles or from the instrument not achieving the adopted contrast limit.

\end{enumerate}
The Roman Coronagraph is attempting to image a mature gas giant in reflected light for the first time, which was deemed infeasible from an artificial earth satellite in 1959 during Nancy Grace Roman's writings in \cite{Roman59}. These results highlight only a subset of things we may learn from the observations of these three first targets. With or without a detection, these observations will inform future Roman Coronagraph campaigns as well as the maturation and observation planning of the future Habitable Worlds Observatory which aims to move beyond measuring Jupiter analogs, setting its sights on measuring the reflected light of Earth analogs. 

\begin{acknowledgments}
I.~Huckabee and D.~Savransky were supported by NASA under award No.~80NSSC24K0216. C.R.D.O.\ acknowledges support from the B. Thomas Soifer Fellowship at the California Institute of Technology. J.J.\ Wang was supported by NASA under award 80NSSC24K0087 and by the Sloan Foundation. This research was carried out in part at the Jet Propulsion Laboratory, California Institute of Technology, under a contract with the National Aeronautics and Space Administration (80NM0018D0004). E.\ Bogat acknowledges financial support from the Centre National d'\'Etudes Spatiales (CNES), France (ROR: \url{https://ror.org/04h1h0y33}), within the framework of the Roman Space Telescope space mission. J.H.\ Girard was supported by NASA under awards 80NSSC24K0097 and 80NSSC26K0150. J.\ Hom is supported by NASA under award No. 80NSSC25K0364.

\end{acknowledgments}

%\appendix
% ---------------------------------------------------------------------
% Requires natbib (\citealt). Citation keys are ADS bibcodes.
% If you use AASTeX, these plain table environments still compile;
% swap to deluxetable if you prefer.
% ---------------------------------------------------------------------

% =====================================================================
% Table 1: Directly imaged planets and transiting hot Jupiters
% =====================================================================
\begin{table*}
\centering
\footnotesize
\caption{Masses and effective temperatures of the directly imaged planets and transiting hot Jupiters plotted for comparison in Figure \ref{fig:phasespace}. For the directly imaged planets, $T_{\rm eff}$ is derived from fits of atmospheric models to the planet's spectrum or photometry, or from evolutionary models given the planet's luminosity and the system age, as listed in the $T_{\rm eff}$ method column. For the transiting hot Jupiters we list the published equilibrium temperature, $T_{\rm eq}$, and adopt $T_{\rm eff} \approx T_{\rm eq}$ as their temperatures are mainly dominated by incoming stellar irradiation. Mass methods: ``Dyn.''\ denotes a dynamical mass from a joint orbit fit to the planet's relative astrometry (``rel.\ astrom.''; imaging and/or VLTI/GRAVITY interferometry), Hipparcos--Gaia absolute astrometry of the host star (``abs.\ astrom.''), and/or radial velocities; ``Transit+RV'' denotes a mass from the radial-velocity semi-amplitude combined with the transit-derived inclination; ``Evol.'' denotes a mass inferred from luminosity and age using evolutionary models.}
\label{tab:di_hj}
\begin{tabular}{lcccll}
\hline\hline
Planet & $T_{\rm eff}$ (K) & $T_{\rm eff}$ method & Mass ($M_{\rm J}$) & Mass method & Refs. \\
\hline
\multicolumn{6}{c}{\it Directly imaged planets} \\
\hline
HR 8799 b & $942^{+12}_{-16}$ & Atm.\ retrieval & $6.0^{+0.4}_{-0.3}$ & Atm.\ retrieval, dyn.\ prior$^{a}$ & 1, 2 \\
HR 8799 c & $1159^{+11}_{-12}$ & Atm.\ retrieval & $8.5^{+0.4}_{-0.5}$ & Atm.\ retrieval, dyn.\ prior$^{a}$ & 1, 2 \\
HR 8799 d & $1179^{+31}_{-28}$ & Atm.\ retrieval & $9.19^{+0.08}_{-0.07}$ & Atm.\ retrieval, dyn.\ prior$^{a}$ & 1, 2 \\
HR 8799 e & $1138^{+30}_{-22}$ & Atm.\ retrieval & $7.5\pm0.6$ & Atm.\ retrieval, dyn.\ prior$^{a}$ & 1, 2 \\
51 Eri b & $632\pm13$ & Atm.\ models & $0.88^{+2.71}_{-0.67}$$^{b}$ & Dyn.: rel.\ + abs.\ astrom. & 3 \\
$\beta$ Pic b & $1650\pm150$ & Atm.\ models & $8.7^{+2.6}_{-2.5}$ & Dyn.: rel.\ + abs.\ astrom., RV & 4 ($T_{\rm eff}$), 5 ($M$) \\
AF Lep b & $800\pm50$ & Atm.\ models & $3.68\pm0.48$ & Dyn.: rel.\ + abs.\ astrom., RV & 6 ($T_{\rm eff}$), 7 ($M$) \\
HIP 65426 b & $1500^{+100}_{-200}$ & Evol.\ models & $9\pm3$$^{c}$ & Evol.\ (hot start) & 8 \\
HD 95086 b & $1000\pm200$ & Atm.\ models & $7.2\pm0.7$ & Evol.\ (luminosity + 27\,Myr age) & 9 ($T_{\rm eff}$), 10 ($M$) \\
$\kappa$ And b & $1791\pm69$ & Atm.\ models & $17.3\pm1.8$ & Atm.\ + evol.\ models & 11 \\
\hline
\multicolumn{6}{c}{\it Transiting hot Jupiters ($T_{\rm eff} \approx T_{\rm eq}$)} \\
\hline
HD 189733 b & $1209\pm11$ & $T_{\rm eq}$ & $1.166^{+0.052}_{-0.049}$ & Transit+RV & 12 \\
HD 209458 b & $1449\pm12$ & $T_{\rm eq}$ & $0.685^{+0.015}_{-0.014}$ & Transit+RV, isochrone $M_\star$ & 13 \\
WASP-121 b & $2409\pm24$ & $T_{\rm eq}$ & $1.170\pm0.043$ & Dyn.\ (planet + stellar RV, transit) & 14 \\
WASP-43 b & $1426\pm8.5$ & $T_{\rm eq}$ & $1.998\pm0.079$ & Transit+RV & 15 \\
HAT-P-32 A b & $1835\pm7$ & $T_{\rm eq}$ & $0.68^{+0.11}_{-0.10}$ & Transit+RV & 16 \\
WASP-18 b & $2429^{+77}_{-70}$ & $T_{\rm eq}$ & $10.20\pm0.35$ & Transit+RV & 17 \\
\hline
\end{tabular}

\vspace{1ex}
\begin{minipage}{\textwidth}
\footnotesize
$^{a}$ Posterior of the atmospheric retrieval of \citealt{2024A&A...687A.298N}, which adopts the dynamical masses of \citealt{2022A&A...666A.133Z} (N-body fit to relative astrometry in the 8:4:2:1 resonant configuration) as Gaussian priors.
$^{b}$ Effectively an upper limit; the same fit gives $M < 9.0\,M_{\rm J}$ at $3\sigma$.
$^{c}$ Spans the hot-start COND ($7^{+2}_{-1}\,M_{\rm J}$) and DUSTY ($10\pm2\,M_{\rm J}$) estimates.

\textbf{References:}
(1) \citealt{2024A&A...687A.298N};
(2) \citealt{2022A&A...666A.133Z};
(3) \citealt{2025AJ....169..209B};
(4) \citealt{2014A&A...567L...9B};
(5) \citealt{2026ApJ..1006L..10S};
(6) \citealt{2025A&A...696A...6D};
(7) \citealt{2025AJ....169...30B};
(8) \citealt{2017A&A...605L...9C};
(9) \citealt{2013ApJ...779L..26R};
(10) \citealt{2023AJ....165...85W};
(11) \citealt{2025A&A...702A...4G};
(12) \citealt{2019PASP..131k5003A};
(13) \citealt{2008ApJ...677.1324T};
(14) \citealt{2024AJ....168..231S};
(15) \citealt{2017A&A...601A..53E};
(16) \citealt{2019AJ....157...82W};
(17) \citealt{2020A&A...636A..98C}.
\end{minipage}
\end{table*}

% =====================================================================
% Table 2: Potential reflected-light targets
% =====================================================================
\begin{table*}
\centering
\footnotesize
\caption{Potential reflected-light targets considered by the Roman Community Participation Program. The first semester targets are bolded. The planet's equilibrium temperature is computed from the semi-major axis $a$ and the host star's effective temperature $T_\star$ and radius $R_\star$, assuming the absorbed stellar flux is redistributed over the whole planet:
$T_{\rm eq} = T_\star\,(1-A_{\rm B})^{1/4}\sqrt{R_\star/2a}$.
The planet's effective temperature then includes an intrinsic heat flux, $T_{\rm eff} = (T_{\rm eq}^4 + T_{\rm int}^4)^{1/4}$, with $T_{\rm int} = 150$\,K. The tabulated $T_{\rm eff}$ assumes a Bond albedo $A_{\rm B} = 0.5$; its upper and lower bounds correspond to $A_{\rm B} = 0.3$ and $A_{\rm B} = 0.7$, respectively, to represent possible cloud scenarios. Uncertainties on $a$, $T_\star$ and $R_\star$ are not propagated. %with the assumption that they are small compared with the range spanned by the assumed albedo. 
``True'' masses are derived via an inclination, whether RV or astrometry derived. ``$m\sin i$'' marks minimum masses.}
\label{tab:rl_targets}
\begin{tabular}{lccccccc}
\hline\hline
Planet & Mass ($M_{\rm J}$) & Mass type & $a$ (AU) & $T_\star$ (K) & $R_\star$ ($R_\odot$) & $T_{\rm eff}$ estimate (K) & Refs.\ ($M$, $a$, $T_\star$, $R_\star$) \\
\hline
HD 219077 b & $9.62^{+1.00}_{-0.73}$ & true & 5.935 & 5362 & 1.91 & $164.8^{+4.9}_{-5.4}$ & 1,1,2,3 \\
HD 87883 b & $6.31^{+0.31}_{-0.32}$ & true & 3.77 & 4980 & 0.798557 & $155.2^{+2.0}_{-2.0}$ & 4,4,5,6 \\
HD 39091 b ($\pi$ Men b) & $14.1^{+0.5}_{-0.4}$ & true & 3.28 & 5998 & 1.17 & $175.6^{+7.7}_{-8.9}$ & 7,7,7,7 \\
\textbf{$\upsilon$ And d} & $10.25^{+0.7}_{-3.3}$ & true & 2.51329 & 6156.77 & 1.56 & $211.5^{+14.3}_{-18.0}$ & 9,8,6,8 \\
\textbf{14 Her b} & $8.9^{+1.3}_{-1.7}$ & true & 2.839 & 5338 & 0.93 & $165.0^{+5.0}_{-5.5}$ & 10,10,11,11 \\
55 Cnc d & $3.878\pm0.068$ & $m\sin i$ & 5.6 & 5198 & 0.98 & $154.3^{+1.6}_{-1.7}$ & 13,12,12,12 \\
HD 217107 c & $4.37^{+0.13}_{-0.10}$ & true & 5.922 & 5622 & 1.2245 & $157.9^{+2.9}_{-3.0}$ & 14,14,11,14 \\
$\gamma$ Cep b & $9.4^{+0.7}_{-1.1}$ & true & 1.978 & 4775 & 4.74 & $304.3^{+25.3}_{-33.9}$ & 16,15,17,17 \\
47 UMa d & $1.64^{+0.29}_{-0.48}$ & $m\sin i$ & 11.6 & 5872 & 1.21334 & $152.5^{+1.0}_{-1.0}$ & 18,18,19,19 \\
HD 190360 b & $1.69^{+0.25}_{-0.15}$ & true & 3.965 & 5560 & 1.14 & $163.8^{+4.7}_{-5.1}$ & 20,20,20,11 \\
\textbf{$\epsilon$ Eri b} & $1.00\pm0.10$ & true & 3.53 & 5020.38 & 0.759106 & $155.6^{+2.1}_{-2.2}$ & 21,21,6,6 \\
HD 154345 b & $1.186^{+0.095}_{-0.059}$ & true & 4.158 & 5468 & 0.85 & $157.0^{+2.5}_{-2.7}$ & 14,14,11,11 \\
HD 134987 c & $0.82\pm0.03$ & $m\sin i$ & 5.8 & 5585 & 1.25 & $158.3^{+3.0}_{-3.2}$ & 22,22,22,22 \\
GJ 832 b & $0.99^{+0.09}_{-0.08}$ & true & 3.7 & 3472 & 0.441557 & $150.4^{+0.2}_{-0.2}$ & 23,23,2,19 \\
47 UMa c & $0.540^{+0.066}_{-0.073}$ & $m\sin i$ & 3.6 & 5872 & 1.21334 & $171.8^{+6.8}_{-7.7}$ & 18,18,19,19 \\
\hline
\end{tabular}

\vspace{1ex}
\begin{minipage}{\textwidth}
\footnotesize
\textbf{References:}
(1) \citealt{2022ApJS..262...21F};
(2) \citealt{2023RAA....23e5022X};
(3) \citealt{2013A&A...551A..90M};
(4) \citealt{2021AJ....162..266L};
(5) \citealt{2009ApJ...703.1545F};
(6) \citealt{2021ApJS..255....8R};
(7) \citealt{2020A&A...642A..31D};
(8) \citealt{2011A&A...525A..78C};
(9) \citealt{2010ApJ...715.1203M};
(10) \citealt{2025ApJ...988L..18B};
(11) \citealt{2017AJ....153..136S};
(12) \citealt{2026A&A...705A.190M};
(13) \citealt{2015MNRAS.446.1493B};
(14) \citealt{2025AJ....170...52G};
(15) \citealt{2026AJ....172..242V};
(16) \citealt{2018RNAAS...2....7B};
(17) \citealt{2023A&A...675A.197K};
(18) \citealt{2010MNRAS.403..731G};
(19) \citealt{2019AJ....158..138S} (TIC v8);
(20) \citealt{2026AJ....171..286G};
(21) \citealt{2025AJ....170..301T};
(22) \citealt{2010MNRAS.403.1703J};
(23) \citealt{2023A&A...678A.107P}.
\end{minipage}
\end{table*}
\bibliography{sample701}{}
\bibliographystyle{aasjournalv7}



\end{document}